\documentclass[10pt,a4paper,twocolumn]{article}

\usepackage[a4paper,top=1.5cm,bottom=1.5cm,left=1.5cm,right=1.5cm,columnsep=0.6cm]{geometry}
\usepackage{times}
\usepackage{graphicx}
\usepackage[hyphens]{url}
\usepackage{balance}
\newcommand{\doi}[1]{doi:~\url{#1}}

\usepackage{titlesec}
\titlespacing*{\section}{0pt}{1.2ex plus 0.3ex minus 0.2ex}{0.7ex plus 0.2ex}
\titlespacing*{\subsection}{0pt}{1.0ex plus 0.2ex minus 0.2ex}{0.5ex plus 0.1ex}
\titleformat{\section}{\normalfont\large\bfseries}{\Roman{section}.}{0.6em}{}
\titleformat{\subsection}{\normalfont\normalsize\bfseries\itshape}{\Alph{subsection}.}{0.6em}{}

\usepackage{enumitem}
\setlist{nosep,leftmargin=1.3em,topsep=0.3ex,itemsep=0.2ex}

\usepackage{caption}
\begin{document}

\twocolumn[{%
\begin{center}
{\LARGE\bfseries Artificial Intelligence (AI) Technologies for Next-Generation Radio Astronomy\par}
\vspace{1.2ex}
{\large Yogesh Wadadekar\par}
\vspace{0.6ex}
{\normalsize National Centre for Radio Astrophysics, Tata Institute of Fundamental Research, Pune 411007, India\\
\texttt{yogesh@ncra.tifr.res.in}\par}
\vspace{2.0ex}
\end{center}
\begin{minipage}{\textwidth}
\small
\noindent\textbf{\textit{Abstract}---Next-generation radio observatories such as the
Square Kilometre Array Observatory (SKAO) combine unprecedented instrumental
complexity with data rates measured in terabytes per second. The software
stacks that control these arrays, the operations teams that run them, and the
scientific workflows that exploit their data are all approaching the limits of
what conventional human-scale practice can sustain. This paper argues that
recent advances in artificial intelligence---reasoning-capable large language
models (LLMs), agentic coding systems, and domain-specific deep learning---offer
promising approaches to push these limits in three coupled areas: (1)~AI-assisted
development of telescope monitor-and-control, signal-processing, and calibration
software; (2)~AI-driven operations including anomaly detection, predictive
maintenance, operator copilots, radio frequency interference (RFI) mitigation,
and bounded autonomous safety actions; and (3)~AI augmentation of the radio
astronomy science workflow from calibration and imaging through source finding,
transient discovery, followed by data analysis and publication. Taking the
SKAO as a case study, I survey the state of the art as of 2026, identify
near-term opportunities, adapt established levels-of-automation schemes into a
four-level autonomy framework for observatory control, and discuss the verification,
governance, and workforce challenges that must be solved before these
capabilities can be trusted in production. The SKAO applications described are
the author's proposals for discussion, not deployed systems, and are not
endorsed by SKAO management.}

\end{minipage}
}]

\section{Introduction}
\label{sec:intro}

Radio astronomy has entered an era in which the dominant engineering
challenge is no longer collecting area but the software, computing,
and operational machinery required to turn signals into science. The
SKAO, now in construction, will operate 131{,}072 dipole antennas in
Western Australia (SKA-Low, 50--350\,MHz) and 197 dishes in South
Africa (SKA-Mid, 350\,MHz--15.4\,GHz), with first science verification
data expected around 2027 and full operations by the early
2030s. Its correlators will output multiple terabytes
per second; after real-time reduction on dedicated exascale-class
platforms, the observatory will still archive of order 700\,PB of
science data products per year from the two telescopes. Precursor and
pathfinder facilities---MeerKAT, ASKAP, LOFAR, uGMRT, CHIME---already
generate data at rates that outpace the community's capacity for
manual inspection.

This leads to structural pressures on three fronts. First, the
software required is vast: the full SKAO stack is expected to require
several million lines of code spanning monitor and control (M\&C),
digital signal processing, calibration, imaging, and archive services,
developed over a decade by teams that are small relative to the
task. Second, operations must run continuously at remote, radio-quiet
sites where the number of monitored parameters exceeds human cognitive
capacity and maintenance visits are expensive due to the hostile
terrain. Third, the science yield will inevitably be throttled by limited
human attention towards calibration, imaging, source finding, and follow-up
analysis.

Fortunately, artificial intelligence has advanced strongly on all
these fronts.  This paper examines three coupled domains---AI for
observatory software (Section~\ref{sec:software}), AI for operations
(Section~\ref{sec:operations}), and AI for the radio astronomy science
workflow (Section~\ref{sec:science})---followed by an examination of
the cross-cutting barriers to deployment
(Section~\ref{sec:challenges}). Because the capabilities of model
families and tooling are changing on a timescale of months (and
sometimes weeks!), the technologies named here should be read as a
late 2026 snapshot; the broad concepts developed here should apply
even though the model and tooling stack will surely change.

Throughout, the SKAO serves as the case study, used only to
illustrate the ideas presented. These ideas are the author's own and
are not endorsed by SKAO management in any way. The SKAO applications
discussed here are \emph{proposals} for future implementation; none
is yet deployed at the SKAO. Where I describe methods as deployed or
prototyped, this refers to their status at precursor facilities,
elsewhere in astronomy, or in industry (Table~\ref{tab:maturity}).

\section{AI for Observatory Software}
\label{sec:software}

\subsection{The software burden of a modern array}

A facility such as the SKAO requires: a Tango Controls-based M\&C
layer with thousands of device servers driving individual antenna
elements, receivers, digitisers, and site infrastructure; real-time
correlation, beamforming, and channelisation in CUDA/C++ and firmware
for FPGA platforms; direction-dependent calibration, wide-field
imaging, and deconvolution; automated source finding and cataloguing;
and archive and proposal-handling services. These systems must be
built over a decade or so, maintained for the full design lifetime of
the telescope ($>50$ years), and repeatedly ported as hardware
and software technologies change.

\subsection{State of the art in agentic coding}

AI coding assistance has passed through three phases in recent years:
statistical autocomplete (to $\sim$2020), LLM-based suggestion tools
(2021--2023), and, since 2024, agentic systems that plan, edit across
many files, run tests, and iterate on failures. Reasoning-oriented
models released from late 2024 onward materially improved task
decomposition and long tool-use fidelity. On SWE-bench
Verified~\cite{jimenez2024}, which scores resolution of real GitHub
issues, leading agents exceeded 95\% by October 2026, up from
under 5\% two years earlier, and industry studies report 20--50\%
developer productivity gains on routine work.

These numbers should be read with cautious optimism in an observatory
context: SWE-bench is dominated by general-purpose Python, not
real-time control code, GPU kernels, or firmware. Facility-specific
evaluation suites, built from real M\&C and data processing pipeline
requirements, are a prerequisite for evaluating how helpful LLM
technologies are in the radio telescope context.

\subsection{Where to expect dramatic progress}

\textbf{Monitor and control.} Device server development is highly
repetitive: each antenna, receiver, or infrastructure element
implements a standard interface with state machines, alarm handling,
and configuration schemas.  Given a device specification, an agent can
easily generate the server skeleton, state transitions, attribute and
command definitions, unit and integration tests, and conforming
documentation, leaving engineers to review semantics rather than write
boilerplate code. Safety-critical interlock logic is a natural near-term target
for AI-assisted formal verification processes.

\textbf{Signal processing and pipelines.} Useful roles include
translating algorithm descriptions from the literature into production
implementations; automated profiling and optimisation of GPU kernels,
memory access patterns, and parallelisation strategies; assisting
ports between CPU, GPU, and FPGA targets---historically one of the
most difficult and labour-intensive activities in radio astronomy
instrumentation---and generating workflow graphs and scheduling
policies for multi-stage processing chains.

\textbf{User-facing services.} Natural-language interfaces spanning
engineering and science data archives, proposal tools, and pipeline
documentation can let non-specialist astronomers run sensitivity
calculations, data queries, and standard reductions without mastering
facility-specific details.

\subsection{Trajectory}

I expect that in the near term (1--2 years) AI will act as a pair
programmer across facility software with human review as the norm,
with gains concentrated in boilerplate-heavy and well-tested code. In
the mid term (2--5 years) agents will begin to draft entire subsystems
from specifications while engineers own architecture, review, and edge
cases. In less than a decade, autonomous maintenance and hardware
re-targeting of legacy pipelines should become commonplace. Throughout,
verification, not code generation, will absorb most human effort.

\section{AI for Observatory Operations}
\label{sec:operations}

\subsection{The operational challenge}

SKAO-scale arrays run 24/7 at remote sites, controlled from centres
that will be hundreds of kilometres away. Operators must simultaneously
track the health of thousands of components, manage observation
queues, respond to weather, mitigate RFI, and diagnose faults while
maximising scientific throughput. Conventional SCADA plus rule-based
alarm management does not scale: alarm counts exceed what operators
can triage, cross-subsystem correlations go unnoticed, and maintenance
remains reactive rather than proactive.

\subsection{Anomaly detection and predictive maintenance}

Models trained on the vast sensor telemetry---temperatures, voltages,
currents, vibration, drive-motor torque, power draw, network
counters---can flag degradations days or weeks before failure, an
approach already mature in aerospace and industrial
settings. Radio-specific targets include dish drive and actuator wear
on SKA-Mid, low-noise amplifier gain and noise-temperature drift,
cryogenic system performance, element-level failures within the vast
131{,}072-element SKA-Low array, and correlator, network, and cooling
infrastructure. Because element failures in a large aperture array
degrade sensitivity and beam quality gradually rather than
catastrophically, statistical detection of drifting elements against
array-wide baselines is particularly valuable. The payoff will be in
fewer unplanned outages, maintenance batched into planned windows, and
efficient deployment of crews to remote sites.

\subsection{The operator copilot}

The most transformative near-term application that is already
achievable with current technology, is an LLM-based assistant that
correlates evidence across subsystems and explains itself in natural
language.  Consider elevated system temperature reported on one
station. The LLM copilot can query telemetry archives for gain,
temperature, and voltage trends over hours to days; cross-reference
maintenance records and known failure modes; correlate with weather
and RFI logs and with neighbouring stations; propose a ranked
root-cause diagnosis---for instance LNA drift traceable to a degrading
cooling loop---and recommend actions with an urgency
estimate. Retrieval-augmented generation over engineering logs, fault
reports, and design documents is essential for the assistant to work well.

\subsection{RFI mitigation and scheduling}

RFI is the ubiquitous operational hazard of ground-based radio
astronomy. Deep learning flaggers are competitive with traditional
threshold-based methods on complex, time-varying
interference~\cite{mesarcik2022}, and low-power spiking networks are
being developed to run such flagging inline in the streaming data
path~\cite{pritchard2025}. Coupled with satellite ephemerides and site
monitoring receivers, learned models can be made to practice
predictive avoidance---steering, blanking, or rescheduling around
known transmitters---rather than post-hoc excision.

AI-based telescope time schedulers can adapt queues continuously to
weather, equipment status, RFI conditions, and calibration state while
balancing competing programmes: filling gaps with suitable filler
observations, reordering when conditions change faster than humans can
react, and coordinating commensal observing across subarrays and
telescopes. The realised gain in efficiency depends on weather
predictability, calibration overheads, and time-allocation policy, but
the increased utilisation will be of great value for a heavily
oversubscribed telescope.

\subsection{A four-level autonomy framework}

A workable design principle separates \emph{safety} actions from
\emph{science} decisions. Safety and equipment protection
actions---stowing dishes against wind, load-shedding during power
events, rerouting data around failed links---should be autonomous and
faster than any human. Science decisions -- revising schedules,
accepting data quality, approving firmware updates -- should remain
human-controlled with AI advice.  I propose four levels, by analogy
with automotive autonomy principles:

\begin{description}[leftmargin=1.6em,style=nextline,font=\normalfont\itshape]
  \item[Level 1:] human operates; AI monitors and alerts.
  \item[Level 2:] AI recommends; human decides and executes.
  \item[Level 3:] AI acts; human monitors and can override.
  \item[Level 4:] full autonomy within predefined safety scenarios. Minimal or zero human intervention needed.
\end{description}

\noindent A plausible allocation places weather protection at Level~4,
adaptive RFI mitigation at Level~3, observation scheduling at Level~2,
and science data quality assessment at Level~1.

The levels themselves are not new: they condense the
Sheridan--Parasuraman levels of automation~\cite{parasuraman2000}, the
SAE J3016 driving levels~\cite{sae2021}, and the E1--E4 mission
autonomy levels used by space agencies~\cite{ecss2008}. What I add are recommendations for 
their adaptation to a radio observatory: (i)~a hard partition between
safety and science functions, with only the former eligible for
Levels~3--4; (ii)~allocation per observatory function rather than per
system, so that one telescope runs several levels at once; and
(iii)~promotion between levels only after a function has run in
shadow or advisory mode against human decisions and met a
facility-defined agreement threshold over a period of time.

\section{AI for Antenna, Receiver, and Propagation Modelling}
\label{sec:antennas}

The instrumentation layer is a further, less explored target for
machine learning. Published work here is mostly from outside radio
astronomy or uses simpler data-driven methods, so this section is
more speculative than the others.

\textbf{Design and optimisation.} Full-wave electromagnetic simulation
of wideband feeds and densely packed aperture arrays is expensive,
which limits how much of the design space can be explored. In antenna
engineering generally, surrogate models trained on ensembles of such
simulations, combined with Bayesian or evolutionary optimisation, are
now an established way to search many coupled parameters at a
fraction of the cost~\cite{akinsolu2020}. Radio astronomy front ends,
with their trade-offs between noise temperature, bandwidth, mutual
coupling, and sidelobe and cross-polarisation response, are natural
candidates, though I am not aware of published applications to
SKA elements.

\textbf{A proposed design workflow.} For an SKA-Low-type log-periodic
element, an AI-assisted loop would: (1)~run a few hundred full-wave
simulations spanning the geometric parameters; (2)~train a neural or
Gaussian-process surrogate predicting embedded pattern, impedance, and
noise temperature across 50--350\,MHz; (3)~optimise on the surrogate
to obtain a Pareto front of sensitivity versus bandwidth and sidelobe
level; (4)~verify selected designs with full-wave simulation, adding
them to the training set where the surrogate disagrees; and (5)~build
and measure prototypes. An LLM agent could script steps (1)--(4) in
existing EM solvers, while engineers set objectives and judge the
trade-offs.

\textbf{Beam modelling.} Aperture-array station beams depend on
placement errors, mutual coupling, soil properties, and failed
elements, so they differ between stations and drift with time.
Data-driven beam models built from holography, using principal
components and Zernike polynomials, already exist for MeerKAT
dishes~\cite{asad2021}. Learned emulators trained on electromagnetic
simulations and checked against holography are a plausible extension
to SKA-Low, where beam accuracy limits wide-field dynamic range.

\textbf{Propagation.} At low frequencies the ionosphere imposes
time-variable, direction-dependent phase errors and Faraday rotation.
Deep learning forecasts of global ionospheric total electron content
from GNSS maps are an active research area~\cite{liu2020}; if
sufficiently accurate, they could supply calibration priors and also inform
the dynamic schedulers of Section~\ref{sec:operations}.

\section{AI for the Radio Astronomy Workflow}
\label{sec:science}

\subsection{Calibration, imaging, and detection}

Machine learning is already changing radio data reduction:

\begin{itemize}
  \item \textbf{Calibration.} Neural networks can judge when
    self-calibration has converged, cutting unnecessary iterations in
    wide-field LOFAR pipelines~\cite{dejong2025}.
  \item \textbf{Imaging and deconvolution.} Plug-and-play and learned-prior
    reconstruction methods are emerging as alternatives to
    CLEAN~\cite{hogbom1974}; the learned AIRI framework matches the image
    quality of the optimisation-based SARA family at much lower cost and
    outperforms CLEAN~\cite{terris2022}. Conditional diffusion models can
    reconstruct sky models directly from dirty images with per-source
    uncertainties, recovering faint-source fluxes far better than
    CLEAN plus conventional source extraction in simulated ALMA data~\cite{drozdova2024}.
  \item \textbf{Source finding and morphology.} Convolutional and transformer
    architectures for detection, deblending, and morphological classification
    have been developed for LOFAR and other survey data, where very large catalogue sizes
    make manual inspection impossible~\cite{chen2026}.
  \item \textbf{Transients and fast radio bursts.} Real-time classification of
    candidate events under severe false-positive pressure, with latency
    budgets short enough to trigger multi-wavelength follow-up while the
    source is still active.
\end{itemize}

Foundation models pre-trained on large heterogeneous radio datasets are a
natural next step, enabling transfer across telescopes, frequency bands,
resolutions, and science cases in the way that language and vision foundation
models transfer across downstream tasks. Radio astronomy is unusually
well-positioned for this: its archives are large, homogeneously formatted, and
open.

\subsection{Analysis, literature, and publication}

Beyond pipelines, AI touches the rest of the
workflow. Simulation-based inference allows parameter estimation where
likelihoods are intractable~\cite{cranmer2020}, which is common in
cosmological and interstellar-medium analyses of radio data.  Anomaly
detection over survey catalogues surfaces unusual objects and
candidate new source classes---arguably the highest-value use of AI on
SKA-scale surveys, where the discovery space will likely exceed any
predefined target list. Automated cross-matching supports
multi-wavelength characterisation of radio sources at catalogue scale.

Retrieval-augmented systems built on ADS and arXiv give citation-grounded
literature synthesis, and LLMs can help draft proposals and check their
feasibility, or support proposal review, though allocation decisions must
remain human. End-to-end research agents have progressed from proofs of
concept~\cite{lu2024} to domain-specialised multi-agent systems such as
Denario~\cite{denario2025}, which combines idea generation, literature
checking, methodology planning, code execution, and paper drafting. Such systems are emerging from astronomy-adjacent
communities, so radio-astronomy-specific agents will be available soon.

\begin{table}[t]
\centering
\small
\setlength{\tabcolsep}{4pt}
\renewcommand{\arraystretch}{1.05}
\caption{Maturity of AI applications elsewhere as of 2026 (none is yet
deployed at the SKAO) and proposed SKAO autonomy level
(Section~\ref{sec:operations}).}
\label{tab:maturity}
\begin{tabular}{@{}p{3.6cm}p{1.9cm}c@{}}
\hline
\textbf{Application} & \textbf{Maturity} & \textbf{Level} \\
\hline
RFI flagging & Emerging & 3 \\
Transient candidate triage & Deployed & 3 \\
Source finding, morphology & Emerging & 2 \\
Predictive maintenance & Industrial & 2 \\
M\&C code generation & Emerging & 2 \\
Pipeline optimisation & Emerging & 2 \\
Calibration and imaging & Emerging & 2 \\
Beam, propagation models & Emerging & 2 \\
Dynamic scheduling & Prototype & 2 \\
Weather protection actions & Rule-based & 4 \\
Operator copilot & Prototype & 1--2 \\
Anomaly-driven discovery & Prototype & 1 \\
\hline
\end{tabular}
\end{table}

\section{Cross-Cutting Challenges}
\label{sec:challenges}

\textbf{Trust and verification.} Benchmark performance on consumer
software tasks does not guarantee readiness for tasks such as
telescope control or scientific inference. Practical measures include
formal verification of safety-critical generated code; testing
AI-written code at least as strictly as human code; human review at
defined decision points; staged
shadow-mode deployment; and versioned models, prompts, and data.

\textbf{Governance of autonomy.} Facilities need explicit rules on which
functions may run at Levels~3--4, with override and rollback paths, auditable
decision logs, and periodic reassessment as models improve.

\textbf{Hallucination and scientific integrity.} LLMs still
occasionally generate fluent but incorrect
output~\cite{bommasani2021}, such as fabricated references or spurious
source identifications. Grounding in verifiable data products and
automated checks against physical constraints reduce but do not
eliminate the risk.

\textbf{Data governance.} Sending embargoed proposals, proprietary
data, or sensitive engineering detail to commercial AI services may
conflict with collaboration agreements or national policy. Facilities
need to define data handling policies, use on-premise open-weight models
where required, and audit logs.

\textbf{Energy and compute.} Inference will compete with science processing for
power and hardware. A pragmatic balance must be maintained at all times.

\textbf{Workforce.} Roles will shift rather than disappear: engineers
will move toward review, testing, and architecture; operators toward
supervising autonomous systems and handling edge cases; astronomers
toward interpretation, hypothesis generation, and validation of AI
outputs.  Staff development and training must be a continuous
process. AI can also help less well-resourced groups exploit open
SKA-era archives, if model and compute access do not become the new
bottleneck.

\section{Conclusions}
\label{sec:conclusions}

Next-generation radio observatories will be defined as much by their
software, operations, and analysis capability as by their
apertures. AI shows clear promise in all three: coding agents resolve
many real software issues, predictive maintenance is industrially
proven, and learned methods are in use elsewhere for RFI flagging,
source finding, and transient detection.

Four conclusions follow. First, AI for software directly addresses the
decades long, chronic mismatch between the scale of code that radio
facilities need and the size of their development teams, with the
caveat that control and signal-processing code may still be a
challenge for AI.  Second, AI for operations shifts facility
management from reactive monitoring to predictive oversight, buying
observing time through better availability, RFI handling, and
scheduling. Third, AI for science expands what small teams can extract
from SKA-era data volumes, with anomaly-driven discovery in large
surveys the most distinctive opportunity. Fourth, trust, verification,
and governance of autonomy, not raw model capability, will form the
defining constraints on deployment.

Facilities that invest now in evaluation suites, secure model
infrastructure, interdisciplinary teams, and autonomy governance will
be first to convert these capabilities into science.

\section*{Acknowledgment}
The author acknowledges the support of the Department of Atomic Energy,
Government of India, under the project title ``Next Generation
Instrumentation for Radio Astronomy,'' UID number RTI4017.

\end{document}